\documentclass[11pt,letterpaper]{article}

\usepackage[T1]{fontenc}
\usepackage[utf8]{inputenc}
\usepackage{lmodern}
\usepackage{microtype}

\usepackage[margin=1in]{geometry}
\usepackage{setspace}
\usepackage{amsmath,amssymb,amsfonts,amsthm,mathtools}
\usepackage{bm}

\usepackage{graphicx}
\usepackage{booktabs}
\usepackage{multirow}
\usepackage{array}
\usepackage{caption}
\usepackage{subcaption}

\usepackage{xcolor}
\usepackage{enumitem}

\usepackage[numbers,sort&compress]{natbib}
\usepackage{hyperref}
\usepackage[nameinlink,noabbrev]{cleveref}

\hypersetup{
  colorlinks=true,
  linkcolor=blue!55!black,
  citecolor=green!35!black,
  urlcolor=blue!55!black,
  pdfauthor={Author Name},
  pdftitle={Your Paper Title}
}

\usepackage{titlesec}
\titleformat{\section}{\large\bfseries}{\thesection}{0.75em}{}
\titleformat{\subsection}{\normalsize\bfseries}{\thesubsection}{0.75em}{}
\titleformat{\subsubsection}{\normalsize\bfseries}{\thesubsubsection}{0.75em}{}

\newtheorem{theorem}{Theorem}[section]
\newtheorem{lemma}[theorem]{Lemma}

\theoremstyle{definition}

\theoremstyle{remark}

\newcommand{\dd}{\mathrm{d}}

\graphicspath{{figures/}}

\newcommand{\E}{\mathbb{E}}
\newcommand{\Pp}{\mathbb{P}}

\title{Hypercube Edge Slicing: An $n^{1-o(1)}$ Lower Bound}
\author{
  Yufei Wang\thanks{
    School of Computer Science,
    Peking University.
    Email: \texttt{yufei\_wang@stu.pku.edu.cn}
  }
  \and
  Zhihua Zhang\thanks{
    School of Mathematical Science,
    Peking University.
    Email: \texttt{zhzhang@math.pku.edu.cn}
  }
}
\date{}

\begin{document}

\maketitle

\begin{abstract}

We study how many hyperplanes we need at least to slice all the edges of an $n$-dimensional hypercube with vertices $\{-1,+1\}^n$. The problem has a long history and has connection to other research fields such as threshold circuits. We improve the lower bounds and prove that at least $\Omega(n/\log n)$ hyperplanes are needed to slice all the edges.

\end{abstract}


\section{Introduction}
\label{sec:introduction}

The hypercube $Q_n$ with vertex set $\{-1, +1\}^n$ has $n2^{n-1}$ edges. A hyperplane slices an edge if their intersection is exactly one point in the relative interior of that edge. For a hyperplane $\{z\in \mathbb{R}^n:\langle v, z\rangle=\lambda\}$ and an edge $[x,y]$, the hyperplane slices the edge if and only if $(\langle x,v\rangle-\lambda)(\langle y,v\rangle-\lambda)<0$. We consider the question: What is the minimum number of hyperplanes needed to slice all the edges of the hypercube? We write $S(n)$ for the answer.

The hypercube slicing problem dates back to the work of O'Neil \cite{o1971hyperplane}. Grünbaum \cite{grunbaum1972cut} considered the broader problem of cutting all edges of a polytope, while Saks \cite{saks1993slicing} surveyed the hypercube slicing problem and related questions. The problem also has connection to threshold functions and threshold circuits \cite{gotsman1994spectral,PATURI1994257,yehuda2021slicing}.

Several works have investigated the problem in low dimensions. Emamy-Khansary \cite{emamy1986cuts} proved that $S(4)=4$, while Sohler and Ziegler \cite{ziegler2000computing} established $S(5)=5$. Together with Paterson's construction \cite{o1971hyperplane,saks1993slicing}, this implies $S(6)=5$. Emamy-Khansary and Ziegler \cite{dmtcs:2296} obtained further bounds on the maximum number of edges that can be sliced by a prescribed number of hyperplanes in dimensions at most eight. Emamy-K and Arce-Nazario \cite{EMAMYK202166} later introduced a vertex-coloring approach to the four- and five-dimensional cases.

It is conjectured that $S(n)=\Omega(n)$. On the upper-bound side, a classical construction due to Paterson, reported by O'Neil \cite{o1971hyperplane}, gives $S(n)\leq\lceil 5n/6\rceil$ \cite{saks1993slicing}. Soiffer et al. \cite{soiffer2026improved} improved this bound to $S(n)\leq 4n/5+O(1)$. Linear lower bounds have been established under additional restrictions on the hyperplane coefficients \cite{ahlswede1990identity,gotsman1994spectral,alon1988balancing,Sauermann_Xu_2026}. The conjecture remains open for arbitrary hyperplanes.

For the general problem, O'Neil \cite{o1971hyperplane} established the lower bound $S(n)=\Omega(\sqrt{n})$. Yehuda and Yehudayoff \cite{yehuda2021slicing} improved this to $\Omega(n^{0.51})$. Klein \cite{klein2023slicing} subsequently obtained $S(n)=\Omega(n^{2/3}(\log n)^{-4/3})$. More recently, Sauermann and Xu \cite{sauermann2025improved} improved the lower bounds to $S(n)=\Omega\left(n^{13/19}(\log n)^{-32/19}\right).$ Xie \cite{xie2026slicinghypercuberequiresn89} improved the lower bounds to $S(n)=\Omega\left(n^{8/9}/(\log n)^{C}\right).$

\subsection{Main Result}

We use $Q_n=\{-1,1\}^n$, $[n]=\{1,\ldots,n\}$ and real affine forms
\[
                  L_j(x)=b_j+\sum_{i=1}^n a_{ji}x_i
                              \qquad(j\in[m]).
\]
The vertex $x^i$ differs from $x$ in bit $i$ only. A strict cut
of $\{x,x^i\}$ by row $j$ means $L_j(x)L_j(x^i)<0$. Let
$S(n)$ be the least $m$ for which every edge is strictly cut.
Write
\[
 I_i=\{j:a_{ji}\ne0\},\qquad
 h=\frac1n\sum_i |I_i|,\qquad
 p_0(a,k)=\frac{a-1}{a^{k+1}-1}.
\]
In particular $h$ is the \emph{average} column support size.
Throughout, $\log$ is the natural logarithm.

\begin{theorem}[Edge slicing]\label{thm:general}
If $m$ affine hyperplanes strictly slice every edge of $Q_n$, then
for every real $a>1$ and integer $k\ge1$,
\begin{equation}\label{eq:logone}
       n\big(1-hp_0(a,k)\big)\le \big((6a+2)k+2a\big)m .
\end{equation}
Consequently $n=O(m\log(2h))$. For every integer $n\ge1$,
\begin{equation}\label{eq:finite-main}
            S(n)\ge \frac{n}{20\lfloor\log_3 n\rfloor+8},
\end{equation}
and in particular
\begin{equation}\label{eq:mainlog}
           S(n)\ge\left(\frac{\log 3}{20}-o(1)\right)
                                   \frac{n}{\log n}.
\end{equation}
\end{theorem}

\section{Proof}

Since we can do sufficiently small perturbation to the offsets, we can assume $L_j$ is nonzero on every vertices of the cube. Each strictly cut edge persists under sufficiently small perturbations and there are just finitely many forbidden offsets.

A strict cut gives two inequalities. They are
\begin{equation}\label{eq:incidence}
 |L_j(x)|<2|a_{ji}|,\qquad
 |L_j(x)L_j(x^i)|\le a_{ji}^2 .
\end{equation}
Indeed the two scores are $c+a_{ji}x_i$ and $c-a_{ji}x_i$ for $|c|<|a_{ji}|$.

\subsection{One quadratic estimate}

Let $\Pp_{\rm unif}$ denote the uniform probability measure on the Boolean cube $\{-1,1\}^n$. All expectations without a subscript are taken with respect to $\Pp_{\rm unif}$. For real-valued functions $F,G$ on the cube, define the $L^2$ inner product by
\[
    \langle F,G\rangle=\E[F(x)G(x)].
\]

For each $S\subseteq[n]$, the Walsh character associated with $S$ is defined by
\[
    \chi_S(x)=\prod_{i\in S}x_i,
\]
where $\chi_{\varnothing}(x)=1$. The Walsh characters form an orthonormal basis of $L^2(\Pp_{\rm unif})$. Thus every real-valued function $G$ on the cube admits the Fourier expansion
\[
    G(x)=\sum_{S\subseteq[n]}\widehat G(S)\chi_S(x),
\]
where
\[
    \widehat G(S)
    =\langle G,\chi_S\rangle
    =\E[G(x)\chi_S(x)]
    =2^{-n}\sum_{x\in\{-1,1\}^n}
        G(x)\prod_{i\in S}x_i.
\]
By Parseval's identity,
\[
    \E G^2=\sum_{S\subseteq[n]}\widehat G(S)^2.
\]
We say that $G$ has Boolean degree at most $D$ if $\widehat G(S)=0$ whenever $|S|>D$.

For $i\in[n]$, let $x^i$ denote the point obtained from $x$ by flipping its $i$th coordinate, and define
\[
    R_iG(x)=G(x^i),\qquad X_iG(x)=x_iG(x).
\]
For a function $G$ normalized by $\E G^2=1$, define
\begin{equation}\label{eq:coordener}
    e_i=\tfrac14\E(G-R_iG)^2
       =\sum_{S\ni i}\widehat G(S)^2,\quad
    c_i=\langle G,R_iG\rangle=1-2e_i,\quad
    \dd\pi=G^2\,\dd\Pp_{\rm unif}.
\end{equation}
Here $\pi$ is a probability measure on the cube, with $\pi(\{x\})=2^{-n}G(x)^2$.

If $G$ has Boolean degree at most $D$, then $\sum_{i=1}^n e_i=\sum_{S\subseteq[n]}|S|\widehat G(S)^2\le D.$ The same energy bound holds for $|G|$, since $\bigl||G(x)|-|G(x^i)|\bigr|\le |G(x)-G(x^i)|.$

\begin{lemma}\label{lem:skew}
For $L=b+\sum_i a_i x_i$, $t>0$ and $\E_\pi L^2\le t^2$, any $0\le w_i\le1$ satisfy
\begin{equation}\label{eq:skew}
          \sum_i w_i c_i^2\frac{a_i^2}{t^2}
                            \le 4\sum_i w_i e_i+2 .
\end{equation}
In particular, if $\E_\pi L_j^2\le t_j^2$ with $t_j>0$ for all $j$, then
\begin{equation}\label{eq:bigcol}
      \sum_i c_i^2\max_j\frac{a_{ji}^2}{t_j^2}\le 4\sum_i e_i+2m .
\end{equation}
\end{lemma}

\begin{proof}
    Write $u_i=w_i c_i a_i/t$ and let $K$ and $E$ denote $\sum_i w_i c_i^2 a_i^2/t^2$ and $\sum_iw_i e_i$ respectively. For two linear operators $A$ and $B$, write $[A,B]=AB-BA$ for their commutator. Since $X_i$ and $R_i$ are self-adjoint and $R_iX_i=-X_iR_i$, the operator $D_u=\sum_i u_i X_iR_i$ is skew-adjoint. Identifying $L$ with the operator of multiplication by $L$, we have
\[
    [L,D_u]=2\sum_i a_i u_i R_i.
\]
Since $L$ is self-adjoint and $D_u$ is skew-adjoint,
\[
\begin{aligned}
    \langle G,[L,D_u]G\rangle
    &=\langle G,LD_uG\rangle
      -\langle G,D_uLG\rangle\\
    &=2\langle LG,D_uG\rangle.
\end{aligned}
\]
Combining this with the expression for $[L,D_u]$ and the definition of $u_i$, we obtain
\begin{equation}\label{eq:commute}
    tK=\sum_i a_i u_i c_i
    =\langle LG,D_uG\rangle.
\end{equation}

Define $\mathcal A\chi_S=\sum_{i\in S}u_i\chi_{S\setminus\{i\}}$. Then $D_u=\mathcal A^*-\mathcal A$. 
For each $S\subseteq[n]$, the Fourier coefficient of $AG$ at $S$ is
\[
    \widehat{AG}(S)
    =\sum_{i\notin S}u_i\widehat G(S\cup\{i\}).
\]
Since $u_i=0$ whenever $w_i=0$, the Cauchy--Schwarz inequality gives
\[
\begin{aligned}
    \widehat{AG}(S)^2
    &\le
    \left(\sum_{\substack{i\notin S\\w_i>0}}
        \frac{u_i^2}{w_i}\right)
    \left(\sum_{i\notin S}
        w_i\widehat G(S\cup\{i\})^2\right)\le K\sum_{i\notin S}
        w_i\widehat G(S\cup\{i\})^2,
\end{aligned}
\]
where the last inequality follows from $\sum_{i:w_i>0}u_i^2/w_i=K$. 
Summing over all $S\subseteq[n]$ and applying Parseval's identity, we obtain
\[
\begin{aligned}
    \|AG\|_{L^2}^2
    &=\sum_{S\subseteq[n]}\widehat{AG}(S)^2\le K\sum_{S\subseteq[n]}\sum_{i\notin S}
        w_i\widehat G(S\cup\{i\})^2\\
    &=K\sum_{i=1}^n w_i
        \sum_{T\ni i}\widehat G(T)^2=K\sum_{i=1}^n w_ie_i=KE.
\end{aligned}
\]

Write $A=\sum_i A_i$, where
\[
    A_i\chi_S=
    \begin{cases}
        u_i\chi_{S\setminus\{i\}}, & i\in S,\\
        0, & i\notin S.
    \end{cases}
\]
By orthonormality of the Walsh characters,
the adjoint of $A_i$ satisfies
\[
    A_i^*\chi_S=
    \begin{cases}
        0, & i\in S,\\
        u_i\chi_{S\cup\{i\}}, & i\notin S.
    \end{cases}
\]
For $i\ne j$, we have $[A_i,A_j^*]=0$, since adding $j$ and removing $i$ are independent operations on the index set. On the same coordinate,
\[
    [A_i,A_i^*]\chi_S
    =
    \begin{cases}
        -u_i^2\chi_S, & i\in S,\\
        u_i^2\chi_S, & i\notin S,
    \end{cases}
    =u_i^2R_i\chi_S.
\]
Consequently,
\[
    [A,A^*]
    =\sum_{i,j}[A_i,A_j^*]
    =\sum_i u_i^2R_i.
\]
It follows that
\[
\begin{aligned}
    \|A^*G\|_{L^2}^2-\|AG\|_{L^2}^2
    &=\langle G,[A,A^*]G\rangle=\sum_i u_i^2c_i\le\sum_i u_i^2=\sum_i w_i^2c_i^2a_i^2/t^2\le K,
\end{aligned}
\]
where we used $c_i\le 1$ and $0\le w_i\le 1$. Hence $\|A^*G\|_{L^2}^2\le K(E+1)$. 
Since $\|LG\|_{L^2}^2=\E_\pi L^2\le t^2$ and
$D_u=A^*-A$, by \eqref{eq:commute} we have
\[
\begin{aligned}
    tK
    &=\langle LG,D_uG\rangle\le \|LG\|_{L^2}
        \bigl(\|AG\|_{L^2}+\|A^*G\|_{L^2}\bigr)\\
    &\le t\sqrt K(\sqrt E+\sqrt{E+1})\le t\sqrt{K(4E+2)},
\end{aligned}
\]
where the last inequality follows from $(\sqrt E+\sqrt{E+1})^2\le 4E+2$. Since $t>0$, we obtain $K\le 4E+2$, including the trivial case $K=0$. This proves \eqref{eq:skew}, including $K=0$. Assign each column to one maximizing row and take $w_i$ to be the indicator of that assignment for each row in turn. The sets of columns are disjoint, so summation proves \eqref{eq:bigcol}.

\end{proof}

\subsection{Comparison after increasing one exponent}

Suppose every edge is strictly cut by at least one row. For state $s\in\mathbb Z_{\ge0}^m$ put $|s|=\sum_j s_j$ and let
$\delta_j$ denote the $j$th unit vector in this space. Use
\[
 F_s=\prod_{j=1}^m L_j^{s_j},\quad Z_s=\E F_s^2,\quad
 G_s=\frac{|F_s|}{\sqrt{Z_s}},\quad
 \dd\pi_s=G_s^2\,\dd\Pp_{\rm unif},\qquad
 t_j(s)^2=\E_{\pi_s}L_j^2=\frac{Z_{s+\delta_j}}{Z_s}.
\]
Since $F_s$ has Boolean degree at most $|s|$, the energies and overlaps in \eqref{eq:coordener} for $G_s$ satisfy
\begin{equation}\label{eq:massoverlap}
 0\le c_i(s)\le1,\qquad
 \sum_i(1-c_i(s))=2\sum_i e_i(s)\le2|s|.
\end{equation}
We use the degree of $F_s$ only before taking its absolute value.

For each direction $i$ with $I_i\ne\varnothing$, we assign the edge $\{x,x^i\}$ to the row $b_i(x)$ that minimizes
\[
    r_{ji}(x)=\frac{|L_j(x)L_j(x^i)|}{a_{ji}^2}
    \qquad(j\in I_i).
\]
If several rows attain the minimum, we choose the one with the smallest index. This assignment is the same at both endpoints and does not depend on $s$. Since every edge is strictly cut by at least one row, \eqref{eq:incidence} implies that $r_{b_i(x),i}(x)\le 1$. The chosen row does not necessarily cut the edge.

Let $X$ be a uniformly random vertex of the cube. Define the nonnegative quantities
\[
    f_{ji}(s)=\E\left[
        \mathbf{1}_{\{b_i(X)=j\}}G_s(X)G_s(X^i)
    \right],\qquad
    U_i(s)=\sum_{j=1}^m f_{ji}(s+\delta_j).
\]
Each edge is assigned to exactly one row, so $\sum_{j=1}^m f_{ji}(s) =\E[G_s(X)G_s(X^i)]=c_i(s).$ Unlike the sum above, the $j$th term in $U_i(s)$ is computed using $G_{s+\delta_j}$ instead of $G_s$.

\begin{lemma}\label{lem:shift}
Under the cover hypothesis, namely that every edge of the cube is strictly cut by at least one of the $m$ hyperplanes, we have
\begin{equation}\label{eq:shift}
  U_i(s)\le\min\left(1,\ c_i(s)\max_j\frac{a_{ji}^2}{t_j(s)^2}\right),
        \qquad \sum_i U_i(s)\le 6|s|+2m .
\end{equation}
\end{lemma}

\begin{proof}
For fixed $i,s$ abbreviate $\mu_j=t_j(s)^2/a_{ji}^2$ on $I_i$, and choose $j_0$ minimizing $\mu_j$. The identity
\begin{equation}\label{eq:onedensity}
       G_{s+\delta_j}(x)=G_s(x)|L_j(x)|/t_j(s)
\end{equation}
gives, with $b=b_i(X)$,
\[
      U_i(s)=\E\left[G_s(X)G_s(X^i)
                                   \frac{r_{bi}(X)}{\mu_b}\right].
\]

Since the cover hyperthesis, we have $r_{bi}(X)\le 1$. Moreover, by the definition of $j_0$, we have $\mu_b\ge\mu_{j_0}$. Hence $r_{bi}(X)/\mu_b\le 1/\mu_{j_0}$, which gives
\[
\begin{aligned}
    U_i(s)
    &\le \frac{1}{\mu_{j_0}}
        \E[G_s(X)G_s(X^i)]=c_i(s)\max_j\frac{a_{ji}^2}{t_j(s)^2}.
\end{aligned}
\]

On the other hand, by the definitions of $b$ and $j_0$, we have $r_{bi}(X)\le r_{j_0i}(X)$. Thus $r_{bi}(X)/\mu_b\le r_{j_0i}(X)/\mu_{j_0}$. Using \eqref{eq:onedensity}, we obtain
\[
\begin{aligned}
    U_i(s)
    \le \E\left[
        G_s(X)G_s(X^i)
        \frac{r_{j_0i}(X)}{\mu_{j_0}}
    \right]=\E\left[
        G_{s+\delta_{j_0}}(X)
        G_{s+\delta_{j_0}}(X^i)
    \right]=c_i(s+\delta_{j_0})\le 1.
\end{aligned}
\]
Combining these two bounds proves the first inequality. Since $0\le c_i(s)\le 1$ and $U_i(s)\le 1$,
we have $(1-c_i(s))U_i(s)\le 1-c_i(s)$. Combining this with the first inequality gives
\[
\begin{aligned}
    U_i(s)
    \le (1-c_i(s))+c_i(s)U_i(s)\le (1-c_i(s))
        +c_i(s)^2\max_j\frac{a_{ji}^2}{t_j(s)^2}.
\end{aligned}
\]
Now sum and apply \eqref{eq:massoverlap} and \eqref{eq:bigcol}.
\end{proof}

\subsection{Averaging the states}

\begin{lemma}\label{lem:geometric}
Fix $a>1$ and an integer $k\ge1$. Independently in each coordinate
choose $s_j$ with
\[
      \Pp\{s_j=b\}=\frac{(a-1)a^b}{a^{k+1}-1}
                             \quad(0\le b\le k).
\]
If $f_{ji}(s)\in[0,1]$ vanish for $j\notin I_i$, then
\begin{equation}\label{eq:outlower}
    \E_s\sum_j f_{ji}(s+\delta_j)
         \ge \frac1a\left(\E_s\sum_j f_{ji}(s)
                       -\frac{(a-1)|I_i|}{a^{k+1}-1}\right).
\end{equation}
\end{lemma}

\begin{proof}
    
Fix $j\in I_i$ and hold all coordinates other than $s_j$ fixed. Write $p(b)=\Pr(s_j=b)$ and let $(s_{-j},b)$ denote the state obtained by setting the $j$th coordinate to $b$. Substituting $b'=b+1$, we obtain
\[
\begin{aligned}
    \E_{s_j}[f_{ji}(s+\delta_j)]
    &=\sum_{b=0}^k p(b)f_{ji}(s_{-j},b+1)=\sum_{b'=1}^{k+1}
        p(b'-1)f_{ji}(s_{-j},b')\\
    &\ge\frac1a\sum_{b'=1}^k
        p(b')f_{ji}(s_{-j},b')=\frac1a\E_{s_j}
        [f_{ji}(s)\mathbf{1}_{\{s_j>0\}}].
\end{aligned}
\]
Here we used $p(b'-1)=p(b')/a$ and dropped the nonnegative term with $b'=k+1$.
Taking expectations over the remaining coordinates and using $0\le f_{ji}(s)\le1$, we obtain
\[
\begin{aligned}
    \E_s[f_{ji}(s+\delta_j)]
    &\ge\frac1a\E_s
        [f_{ji}(s)\mathbf{1}_{\{s_j>0\}}]=\frac1a\left(
        \E_s[f_{ji}(s)]
        -\E_s[f_{ji}(s)\mathbf{1}_{\{s_j=0\}}]
        \right)\\
    &\ge\frac1a\left(
        \E_s[f_{ji}(s)]-p_0(a,k)
        \right).
\end{aligned}
\]
Since $f_{ji}$ vanishes for $j\notin I_i$, summing over $j\in I_i$ gives
\[
    \E_s\sum_j f_{ji}(s+\delta_j)
    \ge\frac1a\left(
        \E_s\sum_j f_{ji}(s)
        -|I_i|p_0(a,k)
        \right).
\]

\end{proof}

\subsection{Proof of Theorem~\ref{thm:general}}

\begin{proof}
Use the random state from Lemma~\ref{lem:geometric}. By
\eqref{eq:outlower}, the identity $\sum_j f_{ji}=c_i$, Lemma~\ref{lem:shift}, and
\eqref{eq:massoverlap},
\[
 \frac{n-2\E_s|s|-nhp_0(a,k)}{a}
       \le \E_s\sum_i U_i(s)\le6\E_s|s|+2m .
\]

Since $s\in\{0,\ldots,k\}^m$, we have $|s|\le km$, which proves \eqref{eq:logone}. For $n\ge3$, take $a=3$ and $k=\lfloor\log_3 n\rfloor$. Since $n<3^{k+1}$ and both are integers, we have $n\le 3^{k+1}-1$. Hence $nhp_0(3,k) =\frac{2nh}{3^{k+1}-1}\le 2h\le 2m.$
By \eqref{eq:logone}, we obtain $n\le (20k+6)m+nhp_0(3,k)\le (20k+8)m.$
Substituting $k=\lfloor\log_3 n\rfloor$ gives \eqref{eq:finite-main}.
For $n=1,2$, the same bound follows from $m\ge1$.

Finally, since $\lfloor\log_3 n\rfloor=\log n/\log 3+O(1)$, \eqref{eq:finite-main} implies \eqref{eq:mainlog}.
\end{proof}

\section{AI Methodology}
\label{sec:ai}

GPT-6 Astra, GPT-6.2 Astra and GPT-6.3 Astra were extensively used in the theoretical investigation underlying this work. With the research objective specified by the human author, ChatGPT developed the mathematical approach and produced the main lower-bound result, including the new intermediate statements and their proofs.

The AI-generated mathematical arguments were subsequently reviewed and verified by the human author. The author also undertook the primary responsibility for preparing and organizing the manuscript, while ChatGPT provided additional assistance with drafting and editing. The human author assumes full responsibility for the mathematical correctness, appropriate attribution of prior work, and final content of the paper.

\bibliographystyle{alpha}
\bibliography{references}


\end{document}